**This is a preprint of an article under review, as of December 2026.**

# From Infrastructures of Resistance to Infrastructures of Resilience: Data Rescue in 2025/2026

**Kathleen Gregory* (corresponding author) & Louise Bezuidenhout***

*Centre for Science and Technology Studies

Leiden University

## Abstract

Public data came under threat in 2025/2026, as datasets were modified, deleted, and de-funded. In response, a number of distributed data rescue communities emerged to identify, secure, and advocate for at-risk datasets. This article draws on the results of semi-structured interviews with prominent actors in data rescue communities to explore the practices and characteristics of the sociotechnical infrastructure for data rescue and how it could inform more resilient futures. Based on a thematic analysis of our interview data, we find that ‘judicious connections’ (Leonelli, 2023) within and between data communities were key to mobilising, maintaining and strengthening the infrastructure for data rescue. Second, our findings suggest that the data rescue infrastructure in 2025/2026 can be thought of as a *temporary infrastructure of resistance* with particular characteristics: it was rapid and agile in its response; developed through navigating frictions related to ‘rescue repertoires,’ redundancy, and secrecy; and faced challenges related to limited resources. Finally, we suggest that these characteristics can be used to inform the evolution of an *infrastructure of resilience* to protect public data in the future.

Infrastructures are often invisible, operating in the background until moments of breakdown bring them into the spotlight (Star, 1999). The actions of the Trump administration in 2025/2026 rendered infrastructures for federal data in the United States all too visible, as they were (and continue to be) dismantled. Datasets were removed or edited (Freilich & Kesselheim, 2025; Qin & Pessoa, 2026); links providing public access to data were no longer available (Kubale & Levenstein, 2025); and funding for the activities and organizations needed to collect and maintain data was cancelled (Kozlov et al., 2026).

In response to these threats, a number of data rescue communities emerged to engage in distributed efforts to identify and secure at-risk datasets. These communities were based primarily in the United States, but rescue efforts also crossed borders, due to the international importance of government data and the passion of volunteers. These groups organized under the banner of ‘data rescue,’ but broader conversations quickly turned to foreground the need to work toward longer-term forms of resilient public data infrastructure that could bounce back from geopolitical threats (Bosman & Sondervan, 2025; Center for Open Science, 2026).

In this article, we argue that as dispersed data rescue communities connected, they became a critical *temporary infrastructure of resistance*. We also suggest that elements of this infrastructure of resistance can inform the development of an *infrastructure of resilience* to help protect public data in the future.

To develop these ideas, we draw on concepts related to data communities, infrastructures of resistance, and the temporalities of infrastructures. Data rescue groups can be considered to be “data communities,” dynamic groups that come together around sets of shared data practices and epistemic norms (Cavazzoni, 2026; Gregory & Davies, 2026). Within scientific data communities, considered relationships based on shared values and trust enable decisions about how and when to make data publicly available (Leonelli, 2023). We argue that such “judicious connections” (Leonelli, 2023) exist not only within data communities but also between them, providing the connective tissue which bound data communities together into a broader infrastructure for data rescue.

Data communities also form within citizen science or data activist efforts (Milan & Velden, 2016; Ottinger, 2010). While often focused on data collection and production, *preserving* data, e.g. in data rescue, can also be an act of resistance that both co-produces data communities and that is embedded within sets of relational, sociotechnical infrastructures (Currie et al., 2019; Currie & Paris, 2018). The emergent infrastructure for data rescue in 2025/2026 was intended to be *temporary* (Knopp & Grenz, 2026), serving as an interim stopgap, a way to mitigate a current crisis, and as a means of organizing protest. As such, it is similar to the”‘infrastructures of resistance” discussed in literature describing civic protest in other situations. These sociotechnical infrastructures coordinate and govern protest among decentralized, often voluntary groups that coalesce around common demands or collective refusal (Guma, 2026). In the case of data rescue, the infrastructure formed around a collective refusal of the Trump administration's actions affecting public data as well as a shared belief in the importance of that data.

While the data rescue infrastructure was intended to be temporary, infrastructures evolve over time, through processes of emergence, accretion, maintenance and repair (Karasti & Blomberg, 2017a; Star, 1999). Without repair, infrastructures will naturally decay and come to an end (Jackson & Buyuktur, 2014). The endings of infrastructures can however be managed and planned for in graceful ways that allow certain elements to be reassembled into something new (Cohn, 2016). In the case of data rescue, this suggests the possibility for reassembling aspects of the infrastructure for data rescue into a broader "infrastructure of resilience” to further protect federal data from geopolitical threats.

This positioning of data rescue in the literature raises questions: What are the characteristics, points of generative friction, and vulnerabilities of the temporary infrastructure of resistance for data rescue? What potential visions for its future exist? How can it evolve from an infrastructure of resistance to one that is more resilient?

To explore these questions, we conducted semi-structured interviews with 17 prominent data rescuers in 2025/2026. We draw on a thematic analysis of our interview data to make three main arguments. First, we find that judicious connections within and between data communities were key to mobilising, maintaining and strengthening the infrastructure for data rescue. Many of these personal and organizational connections were built on an “installed base” (Star, 1999) of existing relationships. These considered relationships between groups with different expertise are, we believe, key to thinking of more resilient futures. Second, our findings suggest that the data rescue infrastructure in 2025/2026 was a *temporary infrastructure of resistance* that had particular characteristics: it was rapid and agile in its response; developed through navigating frictions related to ‘rescue repertoires,’ redundancy, and secrecy; and faced challenges related to limited resources. Third, we suggest that the experiences and characteristics of this *infrastructure of resistance* can be used to inform the development of an *infrastructure of resilience* to protect federal data in the future. We conclude by suggesting that resilience requires more than returning to the previous status quo, but rather necessitates an infrastructural evolution.

# Background

## Introducing Data Rescue

Data rescue – identifying, copying, and storing potentially at risk data – is similar to the day-to-day activities which occur in digital preservation, i.e. digitalization, updating formats, and adding documentation to make materials at risk of deterioration usable for longer periods of time (Downs & Chen, 2017). We use the term ‘data rescue’ to specifically refer to similar sets of activities undertaken in response to geopolitical threats that undermine data access or preservation..

This form of rescue is not a new phenomenon and has been mobilized to rescue cultural heritage materials throughout the world. For example, Saving Ukrainian Cultural Heritage Online (SUCHO), created in response to the Russian-Ukrainian war, is a volunteer initiative to digitize and preserve materials from Ukrainian cultural heritage institutions (SUCHO, n.d.). The African Built Heritage Project was formed to create multi-dimensional records of endangered architectural structures and sites (Sanaie-Movahed et al., 2026). In the United States, the End of Term Web Archive routinely captures and saves governmental websites to document the federal government’s web presence during presidential transitions (End of Term Web Archive, n.d.); it also was active in data rescue efforts during the first Trump administration.

During the beginning of the 2016 Trump administration, groups of scholars and volunteers organized to prevent environmental data from being removed from federal websites. This “guerilla archiving” movement involved two primary groups: the DataRefuge at the University of Pennsylvania, and the Environmental Data & Governance Initiative (EDGI), a decentralized group of academics and non-profit organizations (Lamdan, 2018). Organizers in these groups hosted hackathon style rescue events, where hundreds of volunteers gathered (Lamdan, 2018). While their efforts were laudable, not much data were actually removed or deleted by the administration in 2016/2017 (Rothfritz, 2026b). The DataRefuge github webpage ultimately became unavailable; EDGI, however, maintained its presence even after the 2016/2017 period, and became part of the broader Public Environmental Data Partners coalition (Rothfritz, 2026b).

Recent critical scholarship identifies important practices and perspectives of data rescuers during the 2016/2017 effort. Laura Rothritz (Rothfritz, 2026b, 2026c) describes how volunteers engaged in “emergency curation,” a form of first aid where they worked to duplicate and redistribute data as quickly as possible. These curation activities were situated in a mode of “anticipatory maintenance,” where volunteers “acted before harm, extending maintenance beyond reactivity to include speculative, future-preserving care” (Rothfritz, 2026b, p. 2). The emergence and subsequent invisibility of volunteer data rescue groups also drew attention to the lack of institutionalized support for maintaining federal data in between times of crisis (Rothfritz, 2026a).

## Data (Rescue) Communities

The groups active in data rescue can be considered *data communities*, “dynamic collectives involving a range of different actors that are united through sets of shared [data] practices and epistemic norms” (Gregory & Davies, 2026). This conceptualization is rooted within the study of scientific communities, which form around (and are formed by) shared “research repertoires:” collections of elements (i.e. norms, technologies, procedures and resources) that “make it practically possible for individuals to cooperate” (Leonelli & Ankeny, 2015, p. 701). We draw on this notion to identify different ‘rescue repertoires’ present within our interview data.

Data practices can both draw boundaries around scientific communities and facilitate entry into them; as people become familiar with norms of working with, managing, and being responsible for data, they become embedded within communities to deeper degrees (Birnholtz & Bietz, 2003). Gregory & Davies (2026) propose different axes around which (scientific) data communities vary, related to disciplinary norms, social orderings, material orderings, data uses, and expertise. They suggest that communities exist at different scales, with different strengths of relations between community members and other data communities. These relationships, which Leonelli (2023) terms “judicious connections,” are rooted in trust and shared values and are important in making decisions related to opening data, data curation, and protection of both data and community members.

Data communities do not just form within academia, but exist, e.g., in environmental citizen science efforts or in other forms of data activism, where activists work to make the lived experiences of community members more visible in data, visualizations, and metrics (Milan & Velden, 2016; Ottinger, 2022). As in other forms of collective action, a few individuals often take leading roles in these activist communities, shouldering much of the burden of the work (Oliver, 1984). Maintaining morale and volunteer engagement is also a challenge complicated by multiple factors, ranging from volunteer burnout, unequal skills and resources, and tensions with more established institutions (Gabrys et al., 2016; Ottinger, 2010).

Although data activism is usually concerned with how data are collected or presented, it has also been linked to data stewardship in the context of previous data rescue efforts (Currie et al., 2019; Currie & Paris, 2018; Rothfritz, 2026b). Drawing on both data activism and archival activism, Curie & Paris (2018) argue that preserving data can be considered to be an act of resistance that co-produces both data and activist communities. They further see data management practices of activists as occurring within sets of relational infrastructures shaped by varying geographies, politics, and temporalities (Currie et al., 2019).

## Infrastructures and their Temporalities

We also believe that data rescue communities and practices must be understood as and within the context of sociotechnical infrastructures, dynamic combinations of people, policies, technologies and content (Edwards, 2010; Star & Ruhleder, 1996). While some public data infrastructures have a long-term presence, they are far from being static entities. Infrastructures are continuously evolving (Karasti & Blomberg, 2017a; Star, 1999), as relationships are reconfigured, new technologies are developed, and actors engage in the often invisible work of maintenance and repair (Eschenfelder & Shankar, 2020; Jackson, 2016; Thomer & Rayburn, 2024).

As described by Star (1999), infrastructures tend to be built on an “installed base” of other systems and relationships. They slowly become embedded into everyday routines until they become almost invisible; this “transparency” means that infrastructures do not need to be re-created every time they are used, but rather operate in the background to support daily practice. Infrastructures become transparent by plugging into other infrastructures and systems via standardized practices and technologies; it is often only when infrastructures break down that they (and their many dependencies) become visible (Star, 1999).

### *Infrastructural Lifetimes: Emerging, Accreting, Maintaining, Decaying, Reassembling*

Infrastructures are therefore not created instantly or via top-down approaches, but rather emerge slowly, through moments of uncertainty full of “ups and downs, false starts, disconnects, dead ends and failures” (Karasti & Blomberg, 2017b, p. 239); some infrastructures never make it through this process and are so much “in-the-making” that they never fully settle into a more cohesive form. Particularly during their emergence, moments of conflict or friction can occur, as the legitimate stakeholders and rules of the game are negotiated (Edwards, 2007). While such frictions can be tense, they are frequently generative (Bates, 2017; Edwards et al., 2011), spurring evolution that can help an infrastructure to develop (Gregory & Strecker, 2026). This evolution is usually a slow process of “accretion,” where an infrastructure incrementally takes hold, inching towards a longer, more robust lifetime (Anand, 2015; Edwards, 2007). Accretion is not a given, but requires maintenance and repair, where infrastructures are transformed in large or small ways. Without this attention, infrastructures will spiral into decay (Jackson & Buyuktur, 2014).

While decay is an ever-present pressure, actively thinking about infrastructural endings and succession planning is encouraged in many practice-oriented frameworks (e.g. Treloar & Woodford, 2025). If planned for, the end of an infrastructure can be a process of “convivial decay,” which is oriented around rearranging relationships between human actors to preserve the legacy of the infrastructure (Cohn, 2016). Different forms of breaking down, or ending, occur at the same time as building up other aspects of an infrastructure. In an analysis of the breakdown of a large scale ocean infrastructure, Steinhardt (2016) highlights that when an infrastructure ends, some component parts can be re-incorporated into new infrastructural assemblages.

### *Temporary Infrastructures of Resistance*

The evolution of infrastructural lifetimes – from emergence to accretion to potential decay – points to a core tension in studying infrastructures: although infrastructures are by nature dynamic and fragile (Borgman et al., 2016), they are often discussed or defined in terms of their robustness or longevity (Edwards, 2010), with long-term persistence indicating a certain legitimacy. Defining infrastructures by their longevity limits the scope of what counts as “an infrastructure,” excluding research into more time-limited forms (Knopp & Grenz, 2026).

Recent work on temporary infrastructures provides insight into different possible infrastructural lifetimes. Drawing on examples of urban infrastructures, Knopp & Grenz (2026) propose an initial classification of different forms of temporary infrastructure. This classification includes *interim* infrastructures that are planned to exist for a given period of time until a return of the permanent infrastructure, as in the case of temporary storage for nuclear waste. Infrastructures of *demise* provide a way to “mitigate crisis or infrastructural decline,” while *event* infrastructures support planned or unplanned collective action around a short-term event, e.g. urban protests. Importantly, these infrastructures are both ‘planned for’ and planned to be temporary, often with a designated end. The evolving nature of infrastructures described previously, however, creates a situation where temporary infrastructures may in fact evolve into something more permanent, given sufficient support and uptake.

The emergent data rescue infrastructure in 2025/2026 exhibits characteristics of many of these temporary forms. It can be seen as an interim, stop-gap infrastructure, one which is designed to mitigate crises, or an infrastructure supporting collective action and protest. Drawing on recent work in urban geography, we argue that the emergent DR infrastructure is also an **‘infrastructure of resistance,’ which we define as an infrastructure that forms in reaction to (perceived) threat, and which shapes how protest is organized, coordinated and governed.** Others who have used this term have explored how digital platforms co-shape activist movements, and how these sociotechnical infrastructures have been mobilized to “challenge entrenched power structures, promote social change, and hold authorities to account” (Guma, 2026, p. 6). The activist communities co-constituting infrastructures of resistance make use of dispersed forms of organizing; employ guerilla-style protest tactics, which can be fairly mundane actions; and coalesce around shared demands and a “collective refusal of the status quo” (Guma, 2026). They are also similar to the activist data communities described earlier, in that they are often composed of volunteers who face tensions related to resourcing and proving the legitimacy of their viewpoints to those in power (Ottinger, 2010). Earlier work highlights the importance of social relationships, claiming that infrastructures of resistance provide frameworks which can scaffold the “radical reorganization of social relations” for both instigating and sustaining social change (Shantz, 2010b). At the heart of these infrastructures are practices and cooperative networks of mutual aid, rooted in values of solidarity, that provide starting points for resistance (Shantz, 2010a).

We bring the above concepts about data communities, the temporalities of infrastructure, and infrastructures of resistance to our analysis of the data rescue efforts of 2025/2026.

## Methodology

We conducted one-hour, semi-structured interviews with 17 prominent individuals in data rescue efforts between November 2025 and May 2026. Interviews were conducted online or in person and were transcribed for analysis using a local version of whispar.ai. Ethical review was received for this study from the Faculty of Social Sciences’ Ethics Review Committee at Leiden University.

Participants were recruited via purposive sampling, followed by further snowball sampling. Participants included key individuals active in various data rescue groups, including the Data Rescue project, EDGI, and data advocacy groups. We also spoke with individuals at repositories, related institutions, and universities. Some participants had been involved in earlier data rescue efforts in 2016/2017; others were new to data rescue. In order to protect participants, we do not provide further description here. Throughout our findings, we refer to participants using participant numbers (PX), and we have removed or modified identifying characteristics from quotations, such as institutional names.

Our interview protocol focused on questions related to rescue practices and motivations, volunteer communities and culture, and the future of rescued data and data rescue infrastructure. Questions were modified according to individuals’ expertise and experience; a sample interview protocol is openly available, along without codebook (Gregory & Bezuidenhout, 2026). We coded transcripts using a combination of deductive and inductive codes in ATLAS.ti. The codebook was developed through rounds of iterative discussion and coding among the two authors. Deductive codes related primarily to the structure of the main sections of the protocol, including community composition and motivations for participation; approaches to data rescue; and long-term planning for the future. The majority of codes were inductive and included funding, types of risk, connections between different communities. Throughout the coding process, we developed themes, which we iteratively discussed as we worked with the coded material in a reflexive thematic analysis (Braun & Clarke, 2006, 2019). Identified themes included the different pacing and lifetimes of data rescue infrastructure, infrastructural characteristics and resilient futures. The themes informed the literature we used to frame and analyse our material and the presentation of our findings.

# Findings

We present our findings to mirror both our main arguments and the lifetime of the data rescue infrastructure. First, we demonstrate the importance of judicious connections between data communities in its emergence. These connections continue to be visible throughout our findings. We then explore the characteristics of this temporary infrastructure of resistance; finally, we present different views about how the data rescue infrastructure could become more resilient.

## Infrastructure Emergence: Judicious Connections between Data Communities

The infrastructure for data rescue (DR) efforts organically expanded from an installed base (Star, 1999) of existing personal and professional relationships. Initial mobilization was rapid, as DR efforts were rooted within extant professional communities with expertise in (federal) data librarianship, open source technologies and data policy. The Data Rescue Project, for example, grew out of the earlier Data Refuge effort from 2017, and was positioned within the research data librarianship community. A first step in its mobilization was to attempt to reconnect actors that had been active in 2017. At the same time, it was important to differentiate the new data rescue effort from the previous one, as support mechanisms and threats had changed. As demonstrated in the below quote, this initial mobilization evolved not out of a desire to create an organization, but rather as a way to re-activate previous relationships:

> *By February 3rd, that's when we started to kick off things. It wasn't like, oh let's create the Data Rescue Project. We knew we didn't want to call it “data refuge” because we didn't want people to think that those mechanisms were going to be there in the same way* [..] *I started putting information about organizations that were pre-existing that I knew about from 2017 [in a Google Doc].. People had forgotten about DataLumos, they had forgotten about EDGI, they had forgotten about the End of Term Archive. All of those efforts I don't think people remembered, so we were trying to make sure people remembered. (P1)*

DR communities also mobilized existing connections with professional organizations. Data curation organizations, e.g., contributed initial (non-monetary) support in the form of networking opportunities. While such organizations gave structure and political weight to the development of data rescue efforts, they also were limited in what they could contribute, as they had their own missions to fulfill with limited resources.

Relationships between organizations were usually facilitated through existing personal relationships with known colleagues. Personal relationships were also mobilized as new actors, not active in 2017, explored ways to participate. This involved strategic, targeted conversations with trusted individuals to get a feel for potential gaps, and to understand the (to that point hidden) infrastructure that was developing around data rescue. While rapid, the emergence of this infrastructure was also careful and secretive, as continued threats created fear and a perceived need for protection. This complicated making connections between new data rescue groups and existing ones, siloing some forms of expertise. Once the secrecy began to break, the possibility emerged to connect these pools of expertise in a structured way that could strengthen the infrastructure:

> *After news broke, people could start to kind of just talk about what's happening. When the Data Rescue Project emerged as a kind of convening point for things, and I started sending people there, I was like I hope this becomes the chain of expert-to-expert that we really need [..] So we kind of shifted into this phase that was more about: can we start to build the structures that are missing to do this. (P4)*

As connections between data rescue communities took shape, a need for coordination also emerged. Coordination was important to avoid redundancies in efforts, to make certain that important data were rescued, and to take advantage of the different expertise, networks, and potential streams of funding that would allow the work to continue.

> *And we each had a different perspective [..] And we've got different funding streams coming into different people. But this is the place where we gather. So instead of each of us doing this research independently, we decided to do the research collectively and in a transparent way so that others could benefit from the little systems that we were putting in place to monitor and mobilize. (P15)*

## Characteristics of the Data Rescue Infrastructure

The above section depicts data rescue infrastructure as emerging in an organic way through forming considered relationships within and between data communities. As a temporary *infrastructure of resistance*, these groups came together around a shared refusal to accept damage to the broader federal data infrastructure and to work to circumvent it. It was also characterised by its agility in response to threats; how it navigated core frictions; and vulnerabilities related to human and financial resources. Throughout our discussion of these characteristics, the importance of careful, trusted relationships remains.

### *Agile: Pivoting in Response to Threats by Adapting Rescue Repertoires*

Throughout data rescue activities, rescuers pivoted and adapted to new situations and threats. They needed to make choices in the moment, based on best effort, which became embedded within and shaped the future of how work and communities were organized:

> *And really [I was] trying as best I could, making choices on the fly that would support that kind of long term durability and knowing that some of it we would regret and it would be a little bit set in stone. But I hope [I got] kind of more right than wrong (P4).*

Emerging threats to federal data were not as simple as data being deleted. Over the course of the first year, rescue communities identified and responded to different categories of threats, which occurred at varied intensities (Table 1). The biggest threat seen by many participants was the threat to data access posed by the de-funding of federal organizations. This resulted in removing critical parts of the broader infrastructure: the people needed to create, manage, and provide access to data in reliable ways.

> *People have been fired. And in fact, in some agencies, in particular at [name removed], they have fired a very large fraction of the employees at the agency. And that means that if there's a broken link, there's nobody there to fix it. There's nobody there who knows what the problem is. It means that for data, any kind of data set that needs someone's approval to get access to it [..] there was nobody to set up a new account. [..] I don't think they were targeting the data. But it meant that the data was at risk. (P8)*

| Threat | Intensity |
| --- | --- |
| Intentional deletion of particular datasets | Less frequent |
| Intentional modification of datasets (e.g. recoding gender variables to binary categories) | More frequent |
| Intentional and unintentional removal of access to data, including de-funding | Most frequent |

Table 1. Categories of threats to federal data identified by participants.

Threats were identified by a continued mix of monitoring of executive orders, examining the text of Project 2025[1], and through relationships with people who were in or close to the government. Sometimes these threats appeared to be rumors, but they were given credence as they were from trusted, well-placed individuals who “probably do know what they are talking about” (P1).  As tips came in, rescue communities acted quickly by adapting normal workflows to accommodate “emergency curation” (Rothfritz, 2026). These approaches, which, drawing on Leonelli & Ankeny (2015), we term ‘rescue repertoires,’ varied between DR communities and were shaped by existing norms about preservation, systems, and community participation.

[1] Project 2025 is a policy document outlining specific steps to transition to a right-wing federal government and consolidate executive power.

One rescue repertoire, grounded primarily in data librarianship communities, entailed targeting individual datasets with associated documentation for rescue. Rescued datasets then flowed into trusted (academic) data repositories with whom rescuers had experience and existing relationships, i.e. DataLumos[2].  Repositories adapted existing metadata schemas and curation/deposit processes to facilitate a rapid response. One example were hackathons where volunteers were trained to create descriptions of data en masse, using established metadata schemas. Another was in how deposit pipelines built to support article publication were modified to allow for rapid, self-deposit of rescued data – a process which circumvented normally stringent curation workflows.

Open source, technologist communities developed a different repertoire: scraping data from federal websites using open standards and systems, such as BaggIt and BitTorrent. SciOp, for example, adopted a decentralized approach to scrape webpages and store content using peer-to-peer file sharing, where copies of parts of datasets were stored on individual nodes owned by data rescuers. Other organizations had sufficient resources to scrape (and make available) the entirety of large data collections and catalogs in a centralized way.

In contrast to 2017, these threats were continuous and intense, requiring sustained attention and action (Majstorovic, 2025). Rescue activities also expanded from 2016/2017 to include another rescue repertoire rooted in data policy communities. This work consisted of advocating for data by communicating the value of public data to lay audiences and policymakers. America’s Essential Data, e.g., worked with communities to create data stories showcasing potential uses of public data; developed monitoring tools; and encouraged public commentary on possible changes to important datasets. Although it emerged in response to threatened data, this type of advocacy work was seen to be necessary to continue in the future:

[2] DataLumos is a repository created for data rescue and is operated by the Inter-university Consortium for Political and Social Research (ICPSR).

> *So we need to protect it [public data] on one hand, and it's better than nothing. But we also, even under the most data-friendly administrations, there's so much room for improvement. And so I think the type of work that we've been doing around storytelling and public engagement will be even more important. (P15)*

The variety in these approaches, within and between groups, demonstrates that data rescue was shaped by existing community norms and practices, which were quickly adapted in the face of various threats.

### *Generative Frictions within the Data Rescue Infrastructure*

As connections were made between DR communities, the infrastructure began to formalize: workflows were established, areas of expertise were demarcated, and the strain of maintaining (volunteer) communities began to emerge. Frictions and tensions, while always present, became more visible; trust-building and care were important in navigating these tensions in a generative way.

#### *Different Rescue Repertoires and Views of the Future.*

The different approaches to DR described above surfaced frictions, particularly between curation-minded and web scraping communities, as well as between different ideas about making rescued data publicly available. Although this tension was recognized, it was also seen as being generative. As one participant described:

> *There is, I would say, a productive tension around whether-- so when you imagine data rescue, I pretty much put it in three buckets. One is you copy something, you preserve it, and you make it fully accessible. One is you preserve it, but you put it in a dark archive. And one is you let it be. You don't touch it. Those first two categories, you'll get different people set. (P2)*

This productive tension led to developing complementary, overlapping workflows – workflows which strengthened the broader data rescue infrastructure through their diversity, and to some extent, through the duplication of data.

> *The workflow that ended up developing, is that SciOp would go and do the whole website, and the DRP would go after individual web data sets. And we would put our stuff into Data Lumos, and they would back it up in SciOp. And so it actually worked really nicely in that sense. There's a duplication there in a good way, I think. (P1)*

The above quote also points to another friction in our interview data: differing views about data redundancies. While having “lots of copies to keep stuff safe” is an idea that is deeply rooted in digital preservation efforts (LOCKSS Program, 2026), it was not immediately obvious that the benefits of having many copies of rescued data (with different levels of quality) would outweigh the costs. In contrast to 2017, this concern rather quickly abated. One participant described how, in earlier rescue efforts, such redundancies were seen to be “almost shameful” but in the current effort, thinking had shifted: as long as metadata were preserved in conjunction with the data, duplication was viewed as strength, rather than a problem.

This concern is related to tensions regarding the future of rescued data, namely how such data would reintegrate with the scholarly record or with existing datasets and infrastructures at federal organizations. Some participants had the opinion that, given complete metadata and unique DOIs, data could be harmonized to create an authoritative version. Others believed that harmonization was not needed, but that people could (given proper documentation) assess differences in rescued data themselves and make their own decisions about which data was most complete or trustworthy. Both of these views were to some degree based on the assumption that federal data infrastructures would be re-instated or maintained as they had been in the past – and that these organizations could be responsible for providing public access to data. One participant, however, spoke of different imagined futures: one future where multiple versions of data could allow for new and exciting partnerships and another where the burden of responsibility for data would be shifted to the rescuing organization:

> *We don't know what the future is [..] I mean, in my ideal world, in three or four years, we will partner with [Institution X]. We'll be like, look, you've got your public data. We've got your public domain data. And we've been playing with it. And we've been doing all this cool stuff. Let's partner [..] That this becomes just a really fruitful, meaningful way to collaborate. You can imagine much worse scenarios, where it's like, oh, look, we've got a copy of something that doesn't exist anywhere else. So now, are we the stand-up [Institution X] (P2)*

### ***Trust, Secrecy and Care.***

Navigating (potential) frictions required trust to be established, despite differences. Building trust between communities was mediated in different ways. For example, trust was mediated through work practices which allowed communities to prove their capabilities and willingness to compromise:

> *Somehow we ended up talking on Signal. I would get these messages and I was like, I don't know who you are. You're saying you can do these things, but I'm seeing evidence on a website, but I don't see evidence of the backups. I need them to be publicly accessible, relatively quickly. And so that kind of convinced them to create a way to do that. (P1)*

Trust was also mediated through other trusted people, a form of “I know you, you know them, therefore I trust them.” People were trusted with different things. As the above quote shows, communities needed to trust others to actually do the work, when they didn’t have the expertise themselves. They also trusted each other to keep their activities and identities secret, before they were willing (or able) to go public. This trust facilitated navigating not only tensions related to redundant efforts, but also those related to the need for secrecy and the need for revelation:

> *This is our community. These are our people [..] and it's a trust issue. And I felt that I could trust them to say, we did it [rescued a dataset]. We're not ready to publicize it. I think it's like I feel safe in that community. And I feel both safe and I feel responsible to them to be able to say, like, hey, guys, settle down. Like, don't waste your time because we did it. [..] But I said, please keep it to yourself. And they absolutely did (P2)*

Balancing secrecy and revelation is also visible in how data rescue communities framed the discourse around their activities and positioned their public presence. Multiple participants framed data rescue work as being part of the normal work of libraries, while highlighting that federal data are always vulnerable. These framings to some extent downplay and “de-fang” the political nature of data rescue (a form of secrecy) while also drawing attention to (revealing) the persistent problems with public federal data. This also allowed some groups to use the crisis to argue for funding and resources:

> *And our visibility was very thoughtful and careful. It was like we are doing what libraries have always done. We are doing nothing that is about the things that are happening now..[..] And, which was both true and not because we really had shifted our priorities and at the same time, it emerged that, I don't know, this is a fundamental problem we've been facing for a long time and there haven't been resources for, and that this kind of crisis level thing made it all of a sudden that there were resources. (P4)*

Careful framing and balancing the secrecy/revelation tension was also critical to protecting and caring for community members, who faced often serious risks. For example, institutions faced explicit risks of defunding from the Trump administration (Blinder, 2026). As a result, some data rescuers could not use the name of their institution in media communications. Data rescuers also faced personal risks that need moderation and careful handling. This was especially true for people at federal organizations providing tips or who were themselves active in DR activities.

DR communities managed such risks by protecting personal identities through using pseudonyms (publicly, within Slack communications, or at work) and by nominating people in ‘safer’ positions to represent the communities publicly. Individuals also managed risk by keeping their job and DR activities intentionally separate, or hidden, from their supervisors. Some had more willingness to let their identities be known, feeling that they were protected by being “a small fish in a big pond” or by the very nerdiness of federal data.

> *I was always the one who was the least concerned about possible threats [..] I think it's just too nerdy and technical for people to care that much. I've never been too concerned [..] It seemed like you have to take a stand for what you believe in, especially when it wasn't that controversial (P12).*

### *Vulnerabilities: Voluntary and Under-funded*

As seen thus far, data rescue infrastructure emerged and adapted in response to threats and crises. This infrastructure was strengthened as communities formalized connections and workflows, recognized and divided expertise, and navigated frictions. We also see vulnerabilities emerging in this infrastructure in terms of the above risks, as well as in relation to the temporary and often voluntary nature of the work.

Many participants described the overall data rescue effort as primarily voluntary, a form of “citizen action” (P2). For some, their own DR work was embedded into expected tasks of academic citizenship or “service to a community” (P3) that was covered by their salary. Those that did not see their work as being voluntary, as it fell within the scope of their organization’s mission, recognized that what they could do was limited by scarce funding and other commitments.

> *But the problem is that there's only a limited amount I can do on this problem with the funding that I have and the way I need to use my funding, my salary time and other*

> *obligations that I have. So I'm limited in how much I can do. And in order to do any technological solutions where I actually need hardware or distribute funds or get more staff or anything like that, I don't have those funds. (P7)*

As in other volunteer groups, it was common in DR communities to have a core group of committed volunteers, who did much of the work, and a larger volunteer body that was more fluid and unpredictable. This was due in part to the unpaid nature of the work:

> *People do cycle in and out. People are involved for a while, and then they leave, and sometimes they come back, which I think is endemic to volunteer organizations. We're not paying people, so we can't expect them to stick around forever. (P12)*

The above quote underscores the point that just having a passionate volunteer corp is not enough. Participants discussed how volunteers needed to be managed and coordinated in ways that make use of the right volunteers effectively. Volunteers also needed to be kept motivated and be cared for, by facilitating personal connections through onboarding meetings and community development. This was seen as a means of helping with retention and avoiding burnout – something all too common when the few are doing the work of the many. Participants explained how burnout was compounded within DR communities by high-stress environments for some volunteers, as they managed the emotional strain of keeping their DR activities secret. Many community organizers whom we spoke with therefore highlighted the need to figure out how to manage burnout and work at a more sustainable pace.

> *I think there's been a bit of attrition to burnout, which is just really common in activist circles. Figuring out how to deal with that, figuring out how to bring on a few more people, not necessarily to accelerate the work but to spread the load is definitely something that I want to do for the community this year. (P13)*

The above quotations also suggest the need to find funding for rescue activities and communities. After the first year, some DR communities received investment from third-party or philanthropic funders for specific roles, such as managing volunteers or for doing particular projects (e.g. data advocacy work). Other communities shifted human resources within institutions to cover the work, where, e.g. the data science team took on the heavy lifting of data rescue activities as part of their regular job. Some participants saw this type of embedding data rescue work into regular professional training or into core issue sets for funders to be a way to work towards longer-term resilience:

> *This just slots into the queue of like environmental, philanthropic issue sets [..] There's going to be a steady state reached where,  it'll just be one of the issues, whether it's tree planting or, fish passage or urban heat islands (P9)*

### Looking towards Resilient Futures

The above progression demonstrates a move amongst participants to begin thinking about the future and to consider how to transition the temporary infrastructure of data rescue to a longer-term one. This would enable more rapid response to future threats so that communities would not need to “spin this up every single time” (P1). Participants had some ideas about how to work towards a more persistent data capacity. One idea which was frequently mentioned was to create a playbook for the future to document tacit processes, decisions which were taken or considered, and lists of expertise that had been mobilized.

Others spoke of more system-wide responses, i.e. how to create persistent forms of a national infrastructure for data with rescue responsibilities. One participant described how the need for this was demonstrated by the example of EDGI, which had arisen in response to threats in 2017, and that was able to quickly mobilize and further develop in the current data rescue effort.

> *I was really struck by how useful it was to have that civic capacity in EDGI [..] the fact that they were stood up in the first administration and then continued, and then were there, that for me just really struck home that we need persistent civic capacity to have a more resilient national data infrastructure [..] (P15)*

Yet another vision was to focus on *international* infrastructure for data, one that could be rooted in relationships, shared mandates and a common vision. This would enable moving beyond thinking about the resilience of individual data repositories to encourage the health and robustness of the entire data ecosystem. One participant described that creating a resilient infrastructure for data would require shared investment, as well as recognizing and advocating for the collective value that data have to a society:

> *We have these layers where we can recognize that we're interdependent and at each of those layers we can say, let's start to invest in each other's long term durability, the same way that we might care about like not losing languages are not losing literatures of a society [..] The view that you have of yourself through your data is*

> *valuable and it needs to be durable. We have a chance to start doing that, changing thinking at a large scale. (P4)*

## Discussion and Conclusions: Towards an Infrastructure of Resilience

The data rescue infrastructure of resistance was used to coordinate and govern different modes of protest and civic action, including the seemingly mundane activities of preserving and scraping data from federal websites and more visible forms of advocacy. While its development was accelerated, this infrastructure was also planned to be temporary, with the (implicit) assumption that the current crisis would eventually abate.

Through practices of maintenance and repair, even infrastructures that are planned to be temporary can evolve and persist in some fashion (Jackson & Buyuktur, 2014; Knopp & Grenz, 2026). Our material indicates that data rescuers are thinking about the next phase of their infrastructure; by doing so pre-emptively, the opportunity arises to create a new assemblage that will both build on the strengths and frictions of the temporary data rescue infrastructure while maintaining its legacy (Cohn, 2016; Steinhardt, 2016).

We are not suggesting a complete new solution to replace long-standing valuable practices around federal data. Our material and the threats from the Trump administration do, however, point to vulnerabilities within the federal data infrastructure, especially related to digital preservation practices, data accessibility and usability, and funding. This indicates a need for further resilience in the system to ensure that data and metadata are “accessible, recoverable, and useful under both normal operations and crisis conditions” (Sutton-Kennedy et al., 2026, p. 5). A more resilient infrastructure could take different forms. It could be a union of existing repositories and communities, united through a loose governance structure, as envisioned by the American Geophysical Union and the Research Data Alliance (Parsons et al., 2026), or it could be something more structured, bringing together existing actors under the umbrella of a nonprofit or international aid organization. In any case, our analysis underscores the importance of building on an installed base of systems and considered relationships (Star, 1999; Leonelli, 2023) and suggests strengths and frictions that can inform future efforts, which we further discuss below.

First and foremost, we contend that **judicious connections between data communities with different sets of expertise should be maintained.** Throughout our material, we see the importance of considered relationships between human actors that were rooted in trust: trust in other groups to perform the rescue work that needed to be done, as well as trust that community members would be protected and cared for. The strength of the data rescue infrastructure was forged by knitting together different data communities, not just through shared social and material orderings (as suggested by Gregory & Davies, 2026), but through common *purposes* of protecting and advocating for public data, an accelerated and intense *pace* of infrastructural development (in response to consistent threats), and key *people*, who had existing relationships that could be mobilized and who were safe enough to speak openly about their activities.

The importance of human actors and their labour (Eschenfelder & Shankar, 2020; Thomer & Rayburn, 2024) in the broader federal data infrastructure also became more visible through its breakdown. The largest threat to public data mentioned by participants were indirect threats, such as the de-funding of organizations, which led to not having people in place to ensure data were made accessible or to do the maintenance work of repairing broken links. While infrastructures are sociotechnical, our analysis foregrounds the importance of the people embedded within them and sees these relationships as being cornerstones to guide infrastructural development.

Maintaining connections between the different data communities involved in data rescue would support cultivating diverse forms of expertise; our material also suggests it would facilitate access to broader volunteer networks and funding streams. Keeping these connections active, at a scale greater than individual relationships, would require developing organizational and governance structures to explicitly include members from different data communities; obtaining (legal) commitments from communities to participate in a longer-term collective endeavor; and continuing cross-pollination and education about the expertise of different groups. Building these trusted relationships at an organizational scale is no easy task, but, as in infrastructures of resistance, these relationships could be rooted in common purposes, shared values of solidarity, and collective networks of mutual aid (Shantz, 2010a).

Networks of mutual aid are important in the second implication arising from our findings: the **continued need to respond to crises in an agile manner**. While long-term preservation of access to federal data is the broader goal, history has repeatedly shown threats to the availability of data and cultural heritage materials (e.g. Sanaie-Movahed et al., 2026; SUCHO, n.d.) A resilient infrastructure should be able to respond agilely to threats, as well as be able to plan those responses in advance (Rothfritz, 2026b). Our analysis demonstrates how data rescue communities rapidly adapted to respond to emerging threats. This agility was fostered through existing standards and workflows for data preservation as well as existing connections with repositories and other data communities. In a more resilient infrastructure, data duplication relationships between repositories and communities could be agreed upon in advance to form a network of mutual aid. These relationships could be similar to data replication efforts in the DataOne community (DataOne, n.d.), where replication agreements based on data characteristics, diverse geographic locations, or existing legal restraints are arranged to facilitate rapid crisis response.

Third, our findings suggest a **need for structured funding streams for staff and resources, as well as strategically incorporating volunteer communities**. While many of the current data rescue activities were performed on a voluntary basis, some communities eventually obtained funding for community managers, research, or technical resources (Narlock, 2025; Peet, 2026). Such funding is a positive step, but short-term, project-based funding (which commonly comes from the federal government) is not a solution for long-term infrastructures (Skinner et al., 2025); diverse funding sources, aside from government funding, are urgently needed. Some of our participants suggested an increased role for international or philanthropic funding for data infrastructure; they also revealed the critical need to communicate the value of data to public audiences to ensure their longer-term financial support for data collection, access, and preservation efforts. While our findings suggest the need for new modes of encouraging funding, they also demonstrate that volunteers do valuable data work (Ottinger, 2010). Volunteers should by no means form the core of a longer-term infrastructure, but a resilient data infrastructure should allow ways for meaningful volunteer participation.

Finally, the **generative tensions we identify also provide lessons for resilient infrastructure**. Our analysis shows that data rescue is not a homogenous practice, but is one composed of different ‘rescue repertoires,’ which were negotiated throughout 2025/2026. Communities came to see the value in having complementary approaches, including both peer-to-peer file sharing as well as storage in established repositories, which could offer new ways of thinking about data preservation. Different rescue repertoires also gave rise to alternative views about the future of rescued data: rather than being concerned about re-establishing an authoritative “version of record” of a dataset, some saw instead the value in having a “record of versions” (COAR, 2021). In this approach, different versions of datasets, along with documentation about their provenance and rescue histories, could be linked together through persistent identifiers, thus establishing a different form of provenance and source authority. Rescuing data also required navigating tensions related to how best to protect, care for, and motivate community members, underscoring that data rescue, like other forms of data work (Davies & Holmer, 2024; Gregory et al., 2026), is far from neutral but is a practice that involves caring for people as well as caring for data.

Taken together, these implications suggest that resilience will not mean a return to the status quo for federal data, but rather will require an infrastructural evolution firmly rooted in the judicious connections formed during a time of crisis.